\ifdefined\XeTeXversion\else\pdfoutput=1\relax\fi
\documentclass[sigconf,nonacm]{compose-acmart}
\usepackage{iftex}
\ifPDFTeX\DeclareUnicodeCharacter{2212}{\textminus}\DeclareUnicodeCharacter{200B}{\hspace{0pt}}\fi
\renewcommand\footnotetextcopyrightpermission[1]{}
\usepackage{xurl}
\usepackage{listings}
\usepackage{array}
\usepackage{pifont}
\usepackage{xcolor}
\definecolor{paperDiffRemoved}{HTML}{663D3D}
\definecolor{paperDiffAdded}{HTML}{24633F}
\definecolor{paperDiffRemovedBg}{HTML}{FFF1F0}
\definecolor{paperDiffAddedBg}{HTML}{EDF7F0}
\newsavebox{\paperdiffbox}
\makeatletter
\g@addto@macro\normalsize{\addtolength{\baselineskip}{0pt plus 0.5pt}}
\makeatother
\title{Compose: Orchestrating Coding Agents for Large-Scale Multi-Repository Code Migrations}
\author{Pantazis Deligiannis}
\orcid{0000-0001-7582-4520}
\email{pdeligia@microsoft.com}
\affiliation{\institution{Microsoft CoreAI}\city{}\country{}}
\author{Rahee Ghosh Peshawaria}
\orcid{0009-0005-4708-8518}
\email{raghosh@microsoft.com}
\affiliation{\institution{Microsoft CoreAI}\city{}\country{}}
\author{Gabriela Martinez Sanchez}
\email{gabrielam@microsoft.com}
\affiliation{\institution{Microsoft CoreAI}\city{}\country{}}
\author{Galen Hunt}
\email{galenh@microsoft.com}
\affiliation{\institution{Microsoft CoreAI}\city{}\country{}}
\renewcommand{\shortauthors}{Pantazis Deligiannis, Rahee Ghosh Peshawaria, Gabriela Martinez Sanchez, Galen Hunt}
\makeatletter
\def\@mkauthors@iii{%
  \hsize=\textwidth
  \global\setbox\mktitle@bx=\vbox{%
    \unvbox\mktitle@bx\par\medskip\centering
    {\@authorfont Pantazis Deligiannis\,\href{https://orcid.org/0000-0001-7582-4520}{\raisebox{-0.1ex}{\includegraphics[height=0.8em]{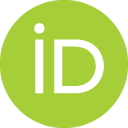}}}, Rahee Ghosh Peshawaria\,\href{https://orcid.org/0009-0005-4708-8518}{\raisebox{-0.1ex}{\includegraphics[height=0.8em]{build/orcid-id.png}}}, Gabriela Martinez Sanchez, Galen Hunt\par}%
    {\@affiliationfont \{pdeligia, raghosh, gabrielam, galenh\}@microsoft.com\par
    Microsoft CoreAI\par}%
    \bigskip\bigskip}}
\makeatother
\begin{document}
\begin{abstract}
Code migrations recur as platforms, dependencies, and architectural requirements change,
and they are costly in legacy code. When each owning team migrates its own code, teams
repeat the same reasoning, implementation, and validation, and the migration is complete
only when every team finds time for it among its other work. Coding agents can adapt
edits to each codebase, but the user directing a migration must still coordinate their
work and review the resulting changes across repositories. We present Compose, an
agentic system for centralized coordination of code migrations. A contract derived from
the user's instructions records the migration goal and constraints, while coding agents
make context\discretionary{-}{}{-}specific edits in each repository. Compose captures
each repository's changes and validation evidence, groups recurring edits and clusters
related groups for review across repositories, and carries review feedback into later,
user\discretionary{-}{}{-}authorized iterations. We evaluated Compose on ten historical
open\discretionary{-}{}{-}source migrations and a parser SDK migration across 350
repositories at Microsoft. Six open\discretionary{-}{}{-}source migrations met all core
requirements in the first iteration, and review feedback led to completion of the other
four. In the SDK migration, 285 repositories passed build and corpus regression checks
in the first iteration; two more iterations completed it. The 4,036 edit occurrences
formed 11 edit groups.

\end{abstract}
\maketitle
\section{Introduction}
\label{sec:1}
Keeping long\discretionary{-}{}{-}lived software secure and maintainable requires
recurring updates as platforms, dependencies, and architectural requirements evolve
\cite{ref15}. A single update, such as replacing a test framework or adopting a revised
SDK API, can touch code owned by many teams, whether in a monorepo or across many
repositories. In legacy codebases, accumulated dependencies, local customizations, and
compatibility constraints make such updates costly to implement and validate
\cite{ref11,ref12}. When each owning team makes the change itself, the teams study the
same requirements and write similar fixes independently. Completion then depends on when
each team can schedule the work among its own priorities \cite{ref12}.

Organizations can reduce this repeated work by assigning the migration to a central team
of engineers, who make the changes and send them to the owning teams for review
\cite{ref12}. Engineers can use tools to apply transformations specified in advance
across the affected code \cite{ref13,ref16,ref20}. Codebases can differ in structure and
abstractions, so meeting the same requirement may require different edits.
LLM\discretionary{-}{}{-}assisted workflows and coding agents can adapt edits to these
differences \cite{ref15,ref27,ref30}.

When coding agents make the edits, the user directing the migration must answer three
questions for each repository: what changes did the agent make, does the final code pass
validation, and are the changes acceptable? The changes need review against the
migration requirements. Across repositories, agents may make similar edits with
differences that matter. Reviewing every diff separately repeats the inspection of
similar edits, while a pull request for one repository does not show how those edits
compare with changes elsewhere.

We present Compose, an agentic system for centralized coordination of code migrations. A
structured contract, derived from the user's instructions, records the migration goal
and constraints, while coding agents make context\discretionary{-}{}{-}specific edits in
each repository. Compose captures the changes and validation evidence for each
repository and organizes related edits for review across repositories. Review feedback
can guide a later, user\discretionary{-}{}{-}authorized run.

We describe how Compose orchestrates coding agents across repositories and organizes
their changes for review. We study the system on ten historical migrations from
open\discretionary{-}{}{-}source projects spanning eight programming languages and on an
internal SDK migration across 350 repositories at Microsoft. The study examines
migration completion, validation outcomes, and the grouping of recurring edits for
review.

\section{Compose Overview}
\label{sec:2}
\begin{figure}[!t]
\centering
\includegraphics[width=\columnwidth]{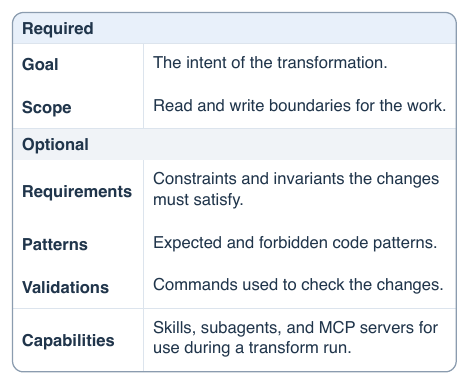}
\caption{A transform contract records the user's migration intent and constraints, patterns and validation commands for assessing changes, and selected execution capabilities.}
\Description{A transform contract records the user's migration intent and constraints, patterns and validation commands for assessing changes, and selected execution capabilities.}
\label{fig:1}
\end{figure}

Compose\footnote{\url{https://github.com/microsoft/compose}} takes natural language
instructions from the user and stores them in a structured \emph{transform contract}
describing the requested migration and a selection of Git repositories to be
transformed, called targets. An optional target catalog, stored in
\texttt{.compose.\allowbreak{}targets.\allowbreak{}json}, lists repositories available
for selection. The contract specifies what should change and how the changes should be
assessed; coding agents decide how to migrate each repository. \autoref{fig:1}
summarizes its six sections.

The \emph{goal} states the intent of the transformation. The \emph{scope} defines read
and write access boundaries: file globs can, for example, restrict edits to
\texttt{src/\allowbreak{}**} while excluding
\texttt{src/\allowbreak{}generated/\allowbreak{}**}. A run selects the repositories; the
\emph{scope} limits the work within them. The \emph{requirements} list the constraints
and invariants the changes must satisfy. The \emph{patterns} section specifies code to
insert, remove, or replace, and code to avoid. These patterns guide editing and provide
criteria for assessing captured changes during execution and review. For example, a
migration could replace a legacy request call:

\par\vspace{3pt}
\begingroup
\setlength{\fboxrule}{0.3pt}
\setlength{\fboxsep}{0pt}
\begin{lrbox}{\paperdiffbox}
\begin{minipage}{\dimexpr\columnwidth-2\fboxrule\relax}
\begin{lstlisting}[basicstyle=\ttfamily\small\color{paperDiffRemoved},backgroundcolor=\color{paperDiffRemovedBg},aboveskip=0pt,belowskip=0pt,xleftmargin=3pt,xrightmargin=3pt]
- await legacy.SendAsync(route, payload);
\end{lstlisting}
\begin{lstlisting}[basicstyle=\ttfamily\small\color{paperDiffAdded},backgroundcolor=\color{paperDiffAddedBg},aboveskip=0pt,belowskip=0pt,xleftmargin=3pt,xrightmargin=3pt]
+ await client.SendAsync(new Request(route, payload), cancellationToken);
\end{lstlisting}
\end{minipage}
\end{lrbox}
\noindent\fbox{\usebox{\paperdiffbox}}\par
\endgroup
\vspace{3pt}

The expected pattern pairs the legacy call with its replacement. A forbidden pattern can
check changed code for legacy calls. Snippets may include placeholders to accommodate
variations across repositories. Pattern matches provide evidence about the specified
changes, but do not establish behavioral correctness.

The \emph{validations} section defines how changes should be checked, for example by
building the code or running tests. Each run records the outcomes and source revisions
so Compose can automatically assess the validation evidence.

The \emph{capabilities} section identifies selected skills, subagents, and MCP servers
that can provide task\discretionary{-}{}{-}specific guidance and tools. Their use is
subject to host availability and workspace policy. Execution instructions require
selected skills when applicable and selected subagents when relevant; MCP tools are
restricted to read\discretionary{-}{}{-}only operations. The user can create a contract
for a new migration or adapt an existing one, adding requirements, patterns, validation
commands, and capabilities as needed.

\begin{figure}[!t]
\centering
\includegraphics[width=\columnwidth]{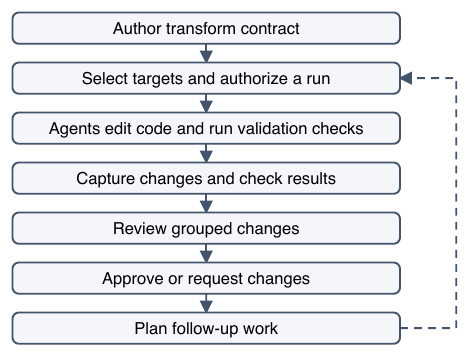}
\caption{Compose coordinates coding agents to migrate one or more repositories under a shared transform contract.}
\Description{Compose coordinates coding agents to migrate one or more repositories under a shared transform contract.}
\label{fig:2}
\end{figure}

\autoref{fig:2} summarizes execution, review, and follow\discretionary{-}{}{-}up.
Through chat with the Compose agent or through the interactive canvas of the GitHub
Copilot plugin, the user can author a contract, select repositories, and authorize a
run. The coding agent assists the user and invokes the agent\discretionary{-}{}{-}facing
command\discretionary{-}{}{-}line interface (CLI) commands on their behalf, while the
canvas provides visual controls to achieve the same outcome. Both interfaces also
support monitoring execution and reviewing the resulting changes.

When a run begins, Compose organizes work across the selected repositories as a
transform iteration (see \hyperref[sec:3]{\S3}). Coding agents inspect source, make
edits, and run applicable validation checks under the workspace policy. Each target has
a separate persistent agent session that can retain local context across editing passes.
Agents edit within their targets' permitted write scopes, and targets with
non\discretionary{-}{}{-}overlapping write boundaries can be migrated in parallel.

Compose captures each target's changes and available validation results during
execution. It deterministically groups mechanically similar edits using abstract syntax
tree (AST) shapes where available, together with concrete change content and
pattern\discretionary{-}{}{-}assessment results. A text\discretionary{-}{}{-}based
parser provides a fallback when a language\discretionary{-}{}{-}specific parser is
unavailable. LLM\discretionary{-}{}{-}based semantic clustering then organizes whole
edit groups into a hierarchical review. The review links edit groups to exact diffs and
available source context. Captured revisions provide a stable basis for decisions even
if the source code later changes. A reviewer can approve changes or request corrections;
these decisions remain separate from execution status and validation results.

Review feedback can guide further transform runs. The user can select
follow\discretionary{-}{}{-}up targets, revise the contract where necessary, and
authorize another run. Successive runs can address remaining corrections, new discovered
issues, or additional repositories as the user works toward the migration goal.

\section{Migration Orchestration}
\label{sec:3}
Compose organizes migration work into one or more iterations. Each iteration covers one
or more user\discretionary{-}{}{-}selected target repositories. Compose assigns a coding
agent session to each target, using the shared transform contract as the seed prompt for
local edits. A transform coordinator in the backend schedules these sessions, monitors
their progress against the contract requirements, and records execution state. Within an
iteration, each agent works in editing passes: automated rounds of work on its target
repository. After each pass, Compose applies deterministic
per\discretionary{-}{}{-}target continuation and stopping rules to captured changes,
validation results, and assessment findings. These rules decide whether another pass is
needed or execution ends for that target. The decision does not require the
cross\discretionary{-}{}{-}target coordinator to act as a central bottleneck.

\begin{figure*}[!t]
\centering
\includegraphics[width=\textwidth,height=0.43\textheight,keepaspectratio]{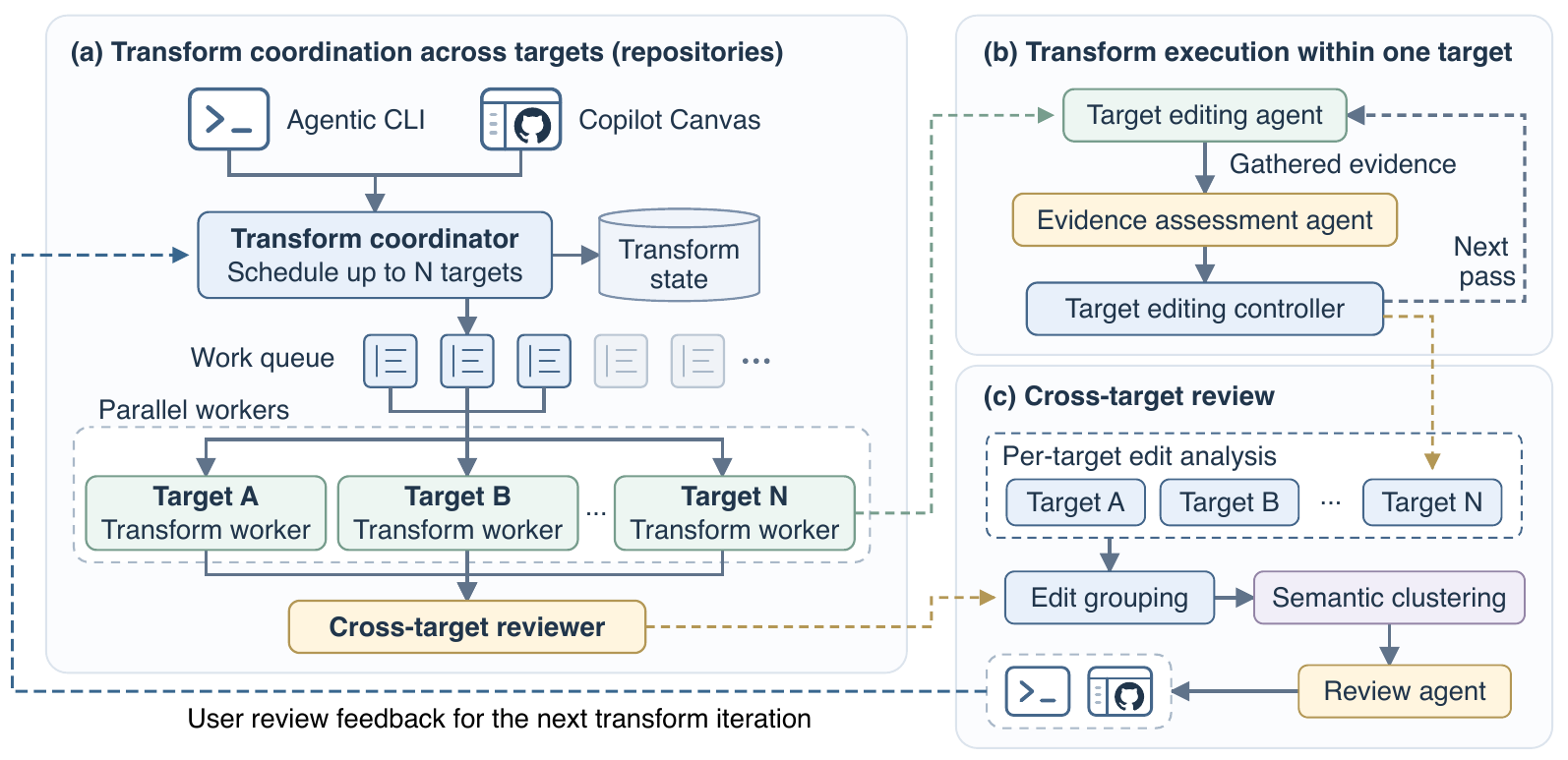}
\caption{Migration workflow in Compose. (a) The coordinator schedules workers to transform the target repositories, with one worker per target and up to N running in parallel. (b) Within each target, the editing agent transforms code in one or more passes. Evidence assessment informs deterministic control of editing passes. (c) Deterministic edit grouping identifies recurring edits, and semantic clustering organizes edit groups into semantic clusters. The resulting hierarchy and review summary are presented for user review through the CLI or canvas. Review feedback can inform a later transform iteration.}
\Description{Migration workflow in Compose. (a) The coordinator schedules workers to transform the target repositories, with one worker per target and up to N running in parallel. (b) Within each target, the editing agent transforms code in one or more passes. Evidence assessment informs deterministic control of editing passes. (c) Deterministic edit grouping identifies recurring edits, and semantic clustering organizes edit groups into semantic clusters. The resulting hierarchy and review summary are presented for user review through the CLI or canvas. Review feedback can inform a later transform iteration.}
\label{fig:3}
\end{figure*}

Once execution has ended for all selected targets and analysis of their captured changes
has caught up, Compose can finalize the cross\discretionary{-}{}{-}target transform
review for the user (see \hyperref[sec:4]{\S4}). The user can inspect the results and
authorize another iteration with feedback or contract edits if needed. \autoref{fig:3}
shows coordination across repositories, editing passes within one target, and review and
follow\discretionary{-}{}{-}up. The user can ask a coding agent to start the run through
the agentic CLI, or start it using the GitHub Copilot canvas's interactive visual
controls.

\subsection{Scheduling and progress}
\label{sec:3-1}
The transform coordinator queues a task for each selected target repository and runs the
migration on up to N target repositories concurrently. Remaining tasks wait until they
can be scheduled. N limits concurrent target work, not the total resources consumed by
model and tool calls within each task.

Parallel scheduling also depends on where the tasks may write. When their write scopes
overlap (for example, when they address the same code area or one scope contains
another), the coordinator runs those tasks sequentially. This check applies to the tasks
managed within the migration.

The coordinator saves progress and evidence for each target independently of its coding
agent session. Short transactions save execution state, while model and tool calls,
including code editing and validation, run outside them. An interruption or failure on
the agent or harness can therefore leave changes in the repository, allowing resumption
of the task from the current state.

If a worker stops unexpectedly, its unfinished task is recorded as failed rather than
automatically repeated, because earlier actions may already have taken effect. Retrying
failed target work uses the saved settings and target selection. Recording progress
separately for each target means that a failure does not discard the results of other
targets. The coordinator can continue scheduling other queued targets within the
concurrency limit, while tasks with overlapping write scopes wait for the conflicting
work to end.

\subsection{Contract-guided editing}
\label{sec:3-2}
Each coding agent uses the source and available checks in its target repository to
determine how to implement the shared transform contract. Code structure and existing
abstractions can require different local changes under the same migration requirements.
Compose leaves these edit and command choices to the agent within its execution policy.
Separate sessions allow each agent to retain repository\discretionary{-}{}{-}local
context across subsequent editing passes.

A transform iteration records one execution over a selected set of repositories using
the latest contract revision at startup. Compose keeps these inputs fixed during an
iteration, so later changes to the contract or target catalog do not redefine work
already in progress. Each agent adapts its edits to local code while following that
iteration's requirements. Changes to the contract or target selection therefore apply
only to a later iteration.

\subsection{Evidence capture and validation}
\label{sec:3-3}
After each editing pass (one automated round of agent work), Compose saves a snapshot of
the target repository's current changes as Git patches. Each capture records the
repository and pass at capture time. These saved captures preserve the changes
independently of the coding agent session and identify the version used for subsequent
assessment and review.

Compose uses GitHub Copilot SDK hooks to observe the coding agent's tool calls and
record validation commands, their outputs, and their outcomes. It matches these commands
to the checks required by the transform contract, recognizing supported command forms
without treating arbitrary commands as interchangeable. Each result is associated with
the code checked: a successful build before further edits does not establish that the
modified code builds. After a pass, Compose runs required checks that have not been
performed or whose recorded results no longer apply to the current code.

If the contract includes expected or forbidden patterns, Compose uses pattern matching
and LLM\discretionary{-}{}{-}based assessments to examine whether the changes satisfy
those constraints. It also assesses whether detected issues, such as build errors,
remain unresolved. These findings supplement, rather than override, recorded validation
outcomes. The saved evidence supports further editing passes (see
\hyperref[sec:3-4]{\S3.4}) and automated and user review of the captured changes (see
\hyperref[sec:4]{\S4}). Execution and validation records remain available even when no
patch is captured.

\subsection{Controlling editing passes}
\label{sec:3-4}
After each editing pass, Compose applies deterministic continuation and stopping rules
for that target. The rules use captured changes, validation results, and assessment
findings. Compose schedules another pass when the evidence identifies work that blocks
completion, subject to limits on the number of passes and continued work without
progress. Execution ends for that target when no such work is identified, a stopping
limit is reached, or a blocker prevents further editing.
LLM\discretionary{-}{}{-}generated findings can inform this decision, but do not make
the continuation decision.

For a subsequent pass, Compose reconstructs the target's task from saved state. It
supplies relevant issue and pattern findings and validation results through as
referenced context artifacts to the target editing agent, with instructions to preserve
completed work and address remaining gaps. This reconstruction supplies explicit
migration context even when the previous coding agent session cannot be resumed.

\begin{figure}[!t]
\centering
\includegraphics[width=\columnwidth]{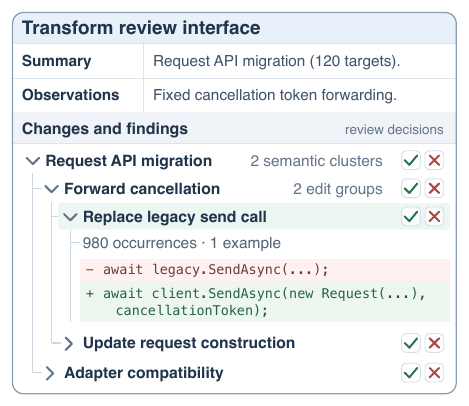}
\caption{Schematic migration review interface. An expanded edit group shows an example diff and review controls. Counts are illustrative.}
\Description{Schematic migration review interface. An expanded edit group shows an example diff and review controls. Counts are illustrative.}
\label{fig:4}
\end{figure}

Execution can finish when the required checks pass and the available assessments
identify no remaining blocking work. It can also stop with unresolved findings when a
stopping limit or blocker prevents further editing. Compose retains the available
changes, validation results, and findings, including records from failed or canceled
executions. Captured changes can contribute to the cross\discretionary{-}{}{-}target
transform review (see \hyperref[sec:4]{\S4}), while execution and validation records
remain available even for targets with no changes to review. These records show what
changed, what was checked, and which concerns remain. The user can inspect this
evidence, approve changes or request corrections, and decide whether another iteration
is needed.

\section{Reviewing Migrations at Scale}
\label{sec:4}
As each target's coding agent carries out the migration, Compose captures code changes
as Git patches and records evidence from validation checks and assessments
(\autoref{fig:3}). This evidence can include build and test results, findings about
expected or forbidden code patterns, and unresolved issues (§3.3).

Large migrations typically produce many occurrences of the same or related edits across
targets. Reviewing each occurrence separately can repeat work and add substantial
reviewer effort; large\discretionary{-}{}{-}scale change reviews can also be
error\discretionary{-}{}{-}prone \cite{ref12}. Compose organizes review at two levels:
deterministic analysis groups mechanically similar changes into edit groups, then
semantic clustering organizes related edit groups under shared labels and explanations.

\begin{figure}[!t]
\centering
\includegraphics[width=\columnwidth]{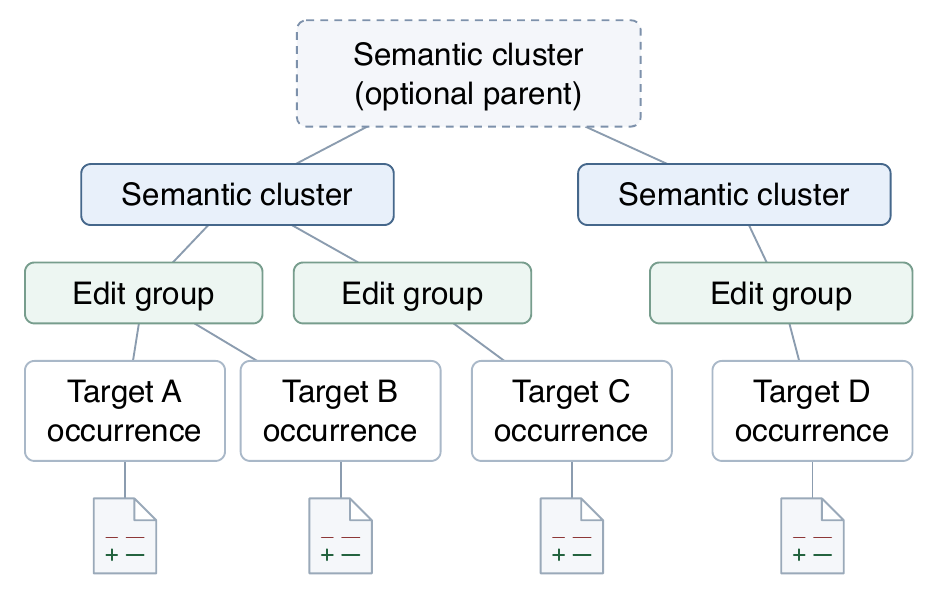}
\caption{Review hierarchy across repositories. Semantic clusters contain edit groups, which link to example occurrences in target repositories. File icons represent captured changes and available context.}
\Description{Review hierarchy across repositories. Semantic clusters contain edit groups, which link to example occurrences in target repositories. File icons represent captured changes and available context.}
\label{fig:5}
\end{figure}

Compose's review interface in the canvas shows an example diff and occurrence count for
an expanded edit group (\autoref{fig:4}). This lets the user inspect an example without
opening each occurrence individually. \autoref{fig:5} shows how the hierarchy links edit
groups to target occurrences. The user can inspect target\discretionary{-}{}{-}specific
diffs and available source context. They can also initiate further
ad\discretionary{-}{}{-}hoc analysis via chat with the Compose agent, which can dig into
specific edit groups, analyze surrounding code context to surface insights on
correctness of groups of code changes. The user can then approve changes or request
corrections with feedback at a selected scope, from semantic clusters and edit groups to
individual files or locations. Each decision applies to the captured changes at that
scope and revision, not to future changes that share its label.

\subsection{Deterministic edit grouping}
\label{sec:4-1}
Compose compares both the structure of an edit and the text it changes to identify
recurring edits across targets. For supported languages, it uses
Tree\discretionary{-}{}{-}sitter to parse the original and modified source represented
in each capture \cite{ref42}. It locates changed regions in captured diffs and uses
available syntax information to identify edit occurrences. If a
Tree\discretionary{-}{}{-}sitter grammar is unavailable for a language, Compose can
instead represent its code as lines of text, without syntax\discretionary{-}{}{-}level
structure.

\begin{figure}[!t]
\centering
\includegraphics[width=\columnwidth]{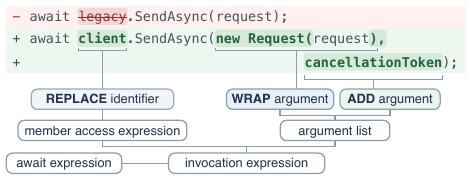}
\caption{An example change and its syntax structure. The edit replaces an identifier, wraps an argument, and adds another argument. Selected AST nodes illustrate part of the syntax structure captured by code shapes.}
\Description{An example change and its syntax structure. The edit replaces an identifier, wraps an argument, and adds another argument. Selected AST nodes illustrate part of the syntax structure captured by code shapes.}
\label{fig:6}
\end{figure}

Each edit is represented by its before and after code shapes and change facts.
\autoref{fig:6} shows selected syntax nodes for a code change created for illustration.
Code shapes preserve syntax\discretionary{-}{}{-}node types, field structure, and child
order, with concrete leaf text kept separately. The facts describe operations on changed
source and their exact before and after text. In this example, \texttt{legacy} becomes
\texttt{client} and \texttt{cancellationToken} is added, while the argument name
\texttt{request} is unchanged. The shapes support structural comparison; the facts
retain the names and values changed by the migration. The same edit with another
argument name, such as \texttt{message}, need not form a separate group; a different
replacement for \texttt{legacy} can contribute different eligible facts.

Compose uses code shapes and change facts to determine which occurrences can share an
edit group. For edits that change non\discretionary{-}{}{-}whitespace text, their
normalized before and after code shapes, edit kind, and the full ordered sequence of
change facts used for grouping must match. Relevant direct findings about expected or
forbidden patterns must also match in identifier, status, and reason. This keeps edits
with different recorded findings separate, even when their syntax is alike. Compose
groups matching occurrences across Git repositories without using repository identity as
a criterion. Each occurrence retains links to its target\discretionary{-}{}{-}specific
diff and available source context so the user can inspect how the edit was applied in
that repository.

\subsection{Semantic clustering of edit groups}
\label{sec:4-2}
The changes needed to satisfy a migration requirement may span several edit groups.
Compose uses an LLM to organize related edit groups into semantic clusters, each with a
label and explanation describing their relationship. The model receives representative
source changes for each group (§4.3) and the migration goal as context. The prompt asks
the model to group edit groups that should be reviewed together, even when the changes
look different, and to keep unexpected or unrelated changes visible. This lets the user
assess how related changes work together, rather than reviewing each edit group in
isolation. Each edit group remains distinct within its cluster, with its occurrences
kept together.

Figure 4 shows the expanded edit group in Compose's canvas review interface. In this
schematic, the edit groups ``Replace legacy send call'' and ``Update request
construction'' appear under the semantic cluster ``Forward cancellation.'' Using the
replacement API involves constructing a request object and passing the caller's
cancellation token to the send call. The cluster brings these different but related code
changes together for review.

Figure 5 shows how each edit group retains its occurrences in individual repositories,
linked to captured changes and available context. Compose can group two or more related
semantic clusters under a parent semantic cluster. In \autoref{fig:4}, ``Request API
migration'' is the parent of ``Forward cancellation'' and ``Adapter compatibility.'' A
semantic cluster may have no parent; the hierarchy adds at most one parent level.

\subsection{Constructing the review hierarchy}
\label{sec:4-3}
To scale to large migrations, Compose organizes saved code changes into edit groups and
semantic clusters in parallel with target execution, rather than waiting for all targets
to finish. As editing continues, new changes may affect the inputs used for clustering.
Compose therefore checks results against current inputs before accepting them. It reuses
a saved cluster assignment only when its inputs still match and its assigned semantic
cluster has no child semantic clusters.

\begin{table*}[t]
\centering
\small
\caption{Measurements from the first transform iteration of each migration. Files and LOC count each pre\discretionary{-}{}{-}migration repository snapshot; \#MF counts migrated files; Changes (+/−) reports added and deleted lines; Req reports the core migration requirements met, out of the total; \ding{51} indicates that all were met. \#SC and \#EG count semantic clusters and edit groups; \%Rep is the percentage of repetitive changes; Time is elapsed time across both stages.}
\label{tab:public-migration-cases}
\begingroup
\fontsize{9}{10.5}\selectfont
\setlength{\tabcolsep}{0pt}
\renewcommand{\arraystretch}{1}
\begin{tabular*}{\textwidth}{@{\extracolsep{\fill}}lrrrrrrrrrr@{}}
\mbox{\textbf{}} & \multicolumn{3}{c}{\mbox{\textbf{Repository}}} & \multicolumn{3}{c}{\mbox{\textbf{Migration}}} & \multicolumn{3}{c}{\mbox{\textbf{Review}}} & \mbox{\textbf{}} \\
\cmidrule(lr){2-4}\cmidrule(lr){5-7}\cmidrule(lr){8-10}
\mbox{\textbf{Benchmark}} & \mbox{\textbf{Language}} & \mbox{\textbf{Files}} & \mbox{\textbf{LOC}} & \mbox{\textbf{\#MF}} & \mbox{\textbf{Changes (+/\discretionary{-}{}{-})}} & \mbox{\textbf{Req}} & \mbox{\textbf{\#SC}} & \mbox{\textbf{\#EG}} & \mbox{\textbf{\%Rep}} & \mbox{\textbf{Time}} \\
\specialrule{0.6pt}{2pt}{2pt}
\mbox{Apache Doris} & \mbox{Java} & \mbox{24,898} & \mbox{3,005,166} & \mbox{35} & \mbox{+1,155 / −126} & \mbox{\ding{51}} & \mbox{19} & \mbox{88} & \mbox{17.3\%} & \mbox{14m 09s} \\
\mbox{deck.​gl} & \mbox{TypeScript} & \mbox{1,787} & \mbox{132,581} & \mbox{215} & \mbox{+7,097 / −7,249} & \mbox{3/6} & \mbox{197} & \mbox{1,710} & \mbox{71.0\%} & \mbox{93m 46s} \\
\mbox{Kubernetes} & \mbox{Go} & \mbox{11,817} & \mbox{1,376,579} & \mbox{418} & \mbox{+925 / −691} & \mbox{3/5} & \mbox{22} & \mbox{129} & \mbox{83.2\%} & \mbox{21m 58s} \\
\mbox{Netty} & \mbox{Java} & \mbox{2,715} & \mbox{264,331} & \mbox{102} & \mbox{+1,961 / −1,220} & \mbox{3/5} & \mbox{109} & \mbox{373} & \mbox{57.9\%} & \mbox{62m 44s} \\
\mbox{Podman} & \mbox{Go} & \mbox{437} & \mbox{45,856} & \mbox{95} & \mbox{+1,365 / −107} & \mbox{\ding{51}} & \mbox{10} & \mbox{26} & \mbox{89.3\%} & \mbox{19m 31s} \\
\mbox{Ray} & \mbox{C++} & \mbox{1,014} & \mbox{89,047} & \mbox{16} & \mbox{+872 / −286} & \mbox{\ding{51}} & \mbox{12} & \mbox{75} & \mbox{20.9\%} & \mbox{17m 15s} \\
\mbox{Redis} & \mbox{C} & \mbox{852} & \mbox{151,670} & \mbox{21} & \mbox{+696 / −356} & \mbox{\ding{51}} & \mbox{30} & \mbox{138} & \mbox{31.6\%} & \mbox{15m 22s} \\
\mbox{Roslyn} & \mbox{C\#} & \mbox{20,374} & \mbox{6,066,483} & \mbox{12} & \mbox{+801 / −156} & \mbox{4/5} & \mbox{11} & \mbox{117} & \mbox{10.4\%} & \mbox{16m 54s} \\
\mbox{rust\discretionary{-}{}{-}libp2p} & \mbox{Rust} & \mbox{384} & \mbox{70,166} & \mbox{98} & \mbox{+1,503 / −677} & \mbox{\ding{51}} & \mbox{12} & \mbox{76} & \mbox{72.0\%} & \mbox{13m 15s} \\
\mbox{Streamlit} & \mbox{Python} & \mbox{2,378} & \mbox{356,968} & \mbox{23} & \mbox{+426 / −97} & \mbox{\ding{51}} & \mbox{6} & \mbox{94} & \mbox{22.4\%} & \mbox{9m 03s} \\
\specialrule{0.6pt}{0pt}{0pt}
\end{tabular*}
\endgroup
\end{table*}

For semantic clustering, Compose sends edit groups to an agent in batches. For each
group, the request includes up to five representative source edits selected across
targets and files. If other representatives are available, Compose stores the complete
available list in an on\discretionary{-}{}{-}disk artifact, which the agent can inspect
with a read\discretionary{-}{}{-}only tool. The agent uses this saved evidence rather
than browsing repository code that may still be changing during execution. Compose
checks batches against the model's context capacity and divides batches that do not fit.

Compose creates parent semantic clusters only after execution has ended for all selected
targets and clustering of all edit groups has finished. This lets it use the latest
available clusters across targets, rather than an intermediate set while editing
continues. If the clusters do not fit in one model request, Compose processes them in
batches and combines the results without changing which edit groups belong to each
semantic cluster. Batching limits individual requests, not total migration memory or
token use; retained evidence and intermediate summaries continue to accumulate.

\subsection{Iterating on review feedback}
\label{sec:4-4}
After the review hierarchy is constructed, a review agent generates a summary and
observations from the migration evidence. The summary describes what changed across
targets during the migration, while observations can focus on one or more semantic
clusters, explaining notable changes or potential concerns. The Compose review canvas
interface (\autoref{fig:4} and \autoref{fig:5}) presents these alongside the hierarchy
of semantic clusters and edit groups. The user can navigate from semantic clusters to
edit groups and their occurrences in individual repositories, opening the corresponding
diffs and inspecting their source context, where available.

The user chooses the scope of each approval or correction request, from a semantic
cluster or edit group to an individual location. A decision can therefore cover related
changes across repositories or address a single occurrence. \autoref{fig:4} illustrates
this range: the user can approve the ``Replace legacy send call'' edit group or request
a correction at the displayed call site. Each decision applies to the captured changes
within its selected scope.

To address the requested corrections, the user selects the relevant feedback and targets
in the canvas and starts another migration iteration. Compose gives each editing agent
the feedback relevant to its repository, together with the migration requirements. The
user can then review the revised code and available validation results, and decide
whether further corrections are needed. Earlier reviews remain available, and decisions
carry forward only when the reviewed content is unchanged.

\section{Evaluation}
\label{sec:5}
We evaluate Compose in two settings: ten historical migrations from popular
open\discretionary{-}{}{-}source projects, together spanning eight programming
languages, and an internal Microsoft SDK migration in which one contract, written by the
SDK team, covers 350 parser\discretionary{-}{}{-}adapter repositories. We examine the
migration outcomes and the extent to which edit grouping and semantic clustering
condense repetitive changes for review.

\subsection{Historical Migration Tasks}
\label{sec:5-1}
We evaluate Compose on ten historical migrations from popular
open\discretionary{-}{}{-}source projects hosted on GitHub. Four migrations replace or
upgrade a dependency: deck.​gl, a browser library for visualizing large datasets and
maps, replaced Tape assertions and the Ocular test runner with Vitest \cite{ref05};
Kubernetes, a platform for managing containerized applications, upgraded its
end\discretionary{-}{}{-}to\discretionary{-}{}{-}end tests from Ginkgo v1 to v2
\cite{ref01}; Podman, a container management tool, replaced the
\texttt{urfave/\allowbreak{}cli} command\discretionary{-}{}{-}line framework with Cobra
\cite{ref03}; and rust\discretionary{-}{}{-}libp2p, a
peer\discretionary{-}{}{-}to\discretionary{-}{}{-}peer networking stack, replaced Prost
with quick\discretionary{-}{}{-}protobuf for Protocol Buffers \cite{ref04}. Two
migrations change data representations: Netty, a Java networking framework, replaced
\texttt{ByteBuf} with \texttt{Buffer} in its HTTP/1.x codec \cite{ref02}, and Redis, an
in\discretionary{-}{}{-}memory database, partitioned its database and expiry
dictionaries by cluster hash slot \cite{ref08}. Two change how components interact:
Apache Doris, a distributed SQL database, moved JDBC and Elasticsearch functionality
behind shared connector interfaces \cite{ref06}, and Ray, a distributed computing
framework, replaced socket communication between workers and the local scheduler with
gRPC \cite{ref07}. The remaining cases concern concurrency and error handling. Roslyn, a
compiler platform, adapted its Csc MSBuild task to support multiple compiler tasks
running in one process with separate build contexts \cite{ref09}. Streamlit, a Python
framework for data apps, replaced user\discretionary{-}{}{-}facing native Python
exceptions with framework error types \cite{ref10}. Together, these ten benchmarks cover
eight programming languages and a wide range of migration requirements.

For each benchmark, we derived a transform contract from the historical pull request
description. Each contract stated the migration goal and its requirements, which we
checked against the pre\discretionary{-}{}{-}migration source. The editing agent
received the contract and pre\discretionary{-}{}{-}migration code, but not the
historical patch, pull\discretionary{-}{}{-}request discussion, or
post\discretionary{-}{}{-}migration code. We ran Compose with
GPT\discretionary{-}{}{-}6.1 Sol at high reasoning effort. An agentic reviewer assessed
whether each result met the requirements and preserved expected behavior. We then
manually compared each result with the historical patch, but did not require an exact
match: different implementations can satisfy the same requirements. After applying the
migration changes, we ran validation checks from each project's CI configuration for all
ten benchmarks; all checks we ran passed.

Table 1 reports measurements from the first transform iteration for each benchmark. Six
migrations met all core requirements in this iteration; the other four (deck.​gl,
Kubernetes, Netty, and Roslyn) met only some. The successful migrations did not always
follow the historical patches. Ray used one bidirectional gRPC stream that carries the
existing FlatBuffer payloads, whereas the historical patch introduced separate typed
RPCs and worker heartbeats. Both designs satisfy the migration requirements but have
different operational characteristics.

Agentic review and manual comparison with the historical patches identified the
remaining gaps in the four partial migrations. In deck.​gl, these were test discovery
and the dependency lockfile. In Kubernetes, they were unsupported API references and a
reporting defect. In Netty, they were an HTTP/1.x handler and a
buffer\discretionary{-}{}{-}release check. In Roslyn, concurrent compiler tasks that
shared a log directory could select the same PID\discretionary{-}{}{-}based trace file
and overwrite each other's trace records. Feedback in later iterations led to completion
of all four migrations.

Across the ten first\discretionary{-}{}{-}iteration patches, Compose organized 27,766
added and deleted lines into 2,826 edit groups (about ten lines per group) and 428
semantic clusters (about 6.6 groups per cluster). The share of repetitive changes
followed the kind of migration. It was highest in the dependency replacements: Podman
(89.3\%), Kubernetes (83.2\%), rust\discretionary{-}{}{-}libp2p (72.0\%), and deck.​gl
(71.0\%). It was lowest in the migrations that changed component interaction,
concurrency, or error handling, from 10.4\% in Roslyn to 22.4\% in Streamlit. The two
levels of the hierarchy condensed different kinds of change. In Kubernetes, edit
grouping reduced 418 migrated files to 129 edit groups. In Roslyn and Streamlit, edit
groups outnumbered migrated files (117 from 12, and 94 from 23), and semantic clustering
did most of the condensation, into 11 and 6 clusters.

\subsection{SDK migration across 350 repositories}
\label{sec:5-2}
We study a multi\discretionary{-}{}{-}repository parser SDK migration in an internal
source\discretionary{-}{}{-}analysis system at Microsoft. The system maintains
Tree\discretionary{-}{}{-}sitter parser adapters for languages, language variants, and
other source formats in 350 Git repositories, one per adapter. When the SDK changes,
these adapters may also need updates. In this migration, the changes concern typed
context construction, ownership references, extension points, and
lifecycle\discretionary{-}{}{-}state APIs, while preserving parser behavior.

We supplied Compose with a migration contract written by the parser SDK team, specifying
the required API changes, expected code patterns, and validation commands. The contract
instructed agents to modify adapter source files while leaving the
Tree\discretionary{-}{}{-}sitter grammars and corpus test fixtures unchanged. These
grammars define the syntax recognized by the parsers. For each repository, validation
consisted of building and packaging the adapter and running its corpus regression tests.

\begin{figure}[!t]
\centering
\includegraphics[width=\columnwidth]{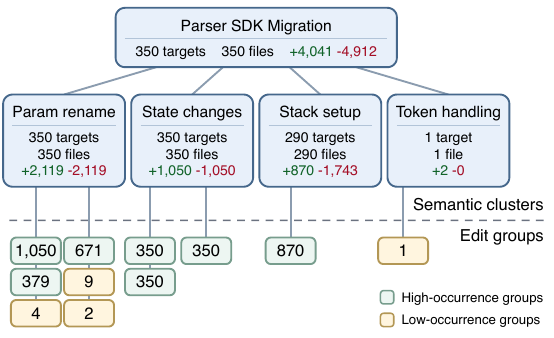}
\caption{Review hierarchy of clustered edits from the SDK migration. Edit groups show occurrence counts; +/\discretionary{-}{}{-} show added/deleted lines. The largest gap in occurrence counts separates high\discretionary{-}{}{-} and low\discretionary{-}{}{-}occurrence groups.}
\Description{Review hierarchy of clustered edits from the SDK migration. Edit groups show occurrence counts; +/- show added/deleted lines. The largest gap in occurrence counts separates high- and low-occurrence groups.}
\label{fig:7}
\end{figure}

For this migration, we selected all 350 repositories as targets. Compose processed them
in parallel using GPT\discretionary{-}{}{-}6.1 Sol with high reasoning effort. In the
first transform iteration, it produced source changes in all 350 targets without further
user input; 66 targets had more than one editing pass. Compose reported that 285 of 350
targets (81\%) passed both validation checks. Among the remaining 65 targets, 64 failed
corpus tests, including 4 that also failed build validation; the corpus check timed out
for 1 target. The iteration took 4h 45m: 2h 50m for the
multi\discretionary{-}{}{-}target migration and 1h 55m for automated review, including
edit grouping and semantic clustering. These times exclude preparation, manual user
review, and follow\discretionary{-}{}{-}up work.

Figure 7 shows the review hierarchy for the changes captured in this iteration. Compose
grouped 4,036 occurrences across 350 targets into 11 edit groups under four semantic
clusters: parameter renames, state changes, stack setup, and token handling. Seven
groups contain 350 to 1,050 occurrences each and account for 4,020 of the total
occurrences (99.6\%). The remaining four groups form a tail of just 16 occurrences
(0.4\%), covering less common parameter renames and token handling for one parser. Users
can therefore review the recurring edits together and give the uncommon changes separate
attention.

After the initial iteration, the SDK team reviewed the changes in the Compose review
canvas and provided feedback for the next iteration. Most feedback concerned
target\discretionary{-}{}{-}specific changes needed to pass corpus tests. Two additional
transform iterations completed the migration.

\subsection{User experience outcomes}
\label{sec:5-3}
Beyond the quality of generated code, directing a migration requires a consistent view
of progress, validation, and changes across repositories. Compose provides a stable
canvas interface backed by saved migration state, rather than requiring the user to
reconstruct that view from agent conversations. The selected targets define the
migration's scope; execution and validation records remain available even for targets
with no captured changes or unsuccessful execution. The user can distinguish work that
has finished from checks that passed, failed, or lack recorded results, and inspect the
available validation outputs. This gives the user a migration\discretionary{-}{}{-}wide
view whose coverage is defined by the selected targets and captured evidence, not by
which activities an agent chooses to mention in a progress summary.

In an agent workflow without an integrated migration view, the user may need
ad\discretionary{-}{}{-}hoc prompts to track how different subagents have progressed,
whether validation commands ran, and what their outputs showed. Logs and persistent
agent sessions can retain this information, but the user or a coordinating agent must
still assemble it across repositories and keep it current. Likewise,
repository\discretionary{-}{}{-}by\discretionary{-}{}{-}repository diff review leaves
the user to identify recurring edits and compare their consistency across targets.
Compose makes the recorded state directly inspectable and organizes captured changes
into edit groups and semantic clusters, with links to individual occurrences.
Ad\discretionary{-}{}{-}hoc analysis can then investigate a particular concern rather
than first reconstructing the migration's status and change inventory.

The SDK migration illustrates this distinction: the recorded outcomes cover all 350
targets, including validation failures and a timeout, while the review hierarchy brings
recurring changes across repositories into one view (§5.2). This organization does not
establish that every change is correct or that all necessary validation has been
performed. Users still assess contextual exceptions and request corrections (§6). Its
intended benefit is to reduce the work of gathering and reconciling evidence before
making those decisions, independently of improvements in code generation.

\section{Reliance on Domain Expert Users}
\label{sec:6}
It is important to note that successfully directing migrations through Compose still
relies on users with expertise in the codebase and migration area to guide consequential
decisions that shared instructions and automated analysis do not resolve. This reliance
spans contract preparation and review: users must identify missing requirements,
distinguish justified edits from superficially similar but incorrect occurrences, and
assess why related changes are needed. The following constraints motivate future work to
help users apply their expertise across a migration without requiring them to inspect
every change independently.

\subsection{Eliciting and refining migration contracts}
\label{sec:6-1}
A comprehensive contract must capture the key migration decisions, including
compatibility requirements and exceptions that may become apparent only after inspecting
affected code. Writing such a contract requires expertise in both the codebase and the
migration area. A user may begin with a migration goal rather than a prepared set of
instructions; requiring all decisions up front would move substantial investigation into
contract preparation. Compose supports revising the contract as user feedback and
guidance emerge, then applying the revised instructions in a subsequent authorized
iteration. This supports refinement, but does not remove the work of discovering missing
requirements or deciding how to resolve them.

Future work could assist this process by examining candidate migration sites, surfacing
variations that require a decision, and asking the user for guidance before applying a
shared rule broadly. The challenge is to distinguish choices that agents can resolve
from local evidence from choices that require user judgment. Proposed requirements
should remain distinguishable from confirmed instructions, with unresolved decisions
made explicit. Evaluation would need to account for the expert effort spent preparing
and refining the contract, not only the time spent executing it.

\subsection{Contextual exceptions within edit groups}
\label{sec:6-2}
Edit groups collect occurrences with matching code shapes, change facts, and relevant
pattern findings (§4.1). This organization can reduce repeated inspection, but
membership does not establish that the same edit is justified at every location. A
representative diff may show a valid replacement while another occurrence requires
different treatment because of its surrounding control flow, API preconditions, or
ownership constraints. Such differences need not appear in the features used for
grouping. Large groups can therefore conceal incorrect instances among many apparently
uniform changes.

Compose exposes individual occurrences and supports ad\discretionary{-}{}{-}hoc
investigation, but identifying useful distinguishing properties currently depends on
codebase expertise. Future work could help users test
context\discretionary{-}{}{-}dependent conditions across a group and isolate occurrences
that violate them or lack sufficient evidence. Additional signals might include resolved
API identities, relevant control\discretionary{-}{}{-}flow conditions, or validation
findings. The aim would be to preserve the efficiency of reviewing recurring changes
together while directing attention to meaningful exceptions. Detecting incorrect
occurrences within otherwise consistent groups would be a more informative evaluation
than group compression alone.

\subsection{Dependencies among cascading edits}
\label{sec:6-3}
A migration edit can require further changes to restore consistency: for example,
changing a return type may require updates to callers, adapters, and tests. These
cascading edits can have different shapes and belong to separate edit groups. Compose's
semantic clustering can bring related groups together, but it does not explicitly
establish which edit necessitated another. Relatedness alone cannot explain whether a
change is required by the migration or merely accompanies it.

Further development could represent these dependencies alongside the review hierarchy,
linking initiating edits to their consequences across files and edit groups. Static
dependency information, captured editing history, and validation diagnostics could
provide evidence for such links; none alone necessarily establishes causality.
Distinguishing supported dependencies from inferred relationships would let users assess
the explanation as well as the patch. This could make review more informative about why
changes were made, while also helping users identify missing consequences or unnecessary
edits.

\section{Related Work}
\label{sec:7}
Google's large\discretionary{-}{}{-}scale\discretionary{-}{}{-}change process shares
migration expertise across teams and coordinates authorization, testing, owner review,
and submission \cite{ref12}. Sourcegraph Batch Changes runs commands from a shared
specification across repositories and tracks changeset checks, review status, and
publication failures \cite{ref20,ref21}. Agentic Batch Changes plans
cross\discretionary{-}{}{-}repository changes using scripts or
repository\discretionary{-}{}{-}local coding agents \cite{ref22}. Moderne runs
programmed OpenRewrite recipes across repository collections, retaining
per\discretionary{-}{}{-}repository diffs, failures, data tables, and revisions
\cite{ref18,ref19}. Compose also centralizes preparation: each iteration records its
contract version and selected targets, and each target records execution and validation
outcomes. Its coding agent interprets the contract's written requirements in each
target's source context.

In Google's monorepo, an LLM\discretionary{-}{}{-}assisted migration workflow uses Kythe
cross\discretionary{-}{}{-}references to find candidate locations, Gemini to propose
edits, and parsing, a model\discretionary{-}{}{-}based check, builds, and tests for
validation \cite{ref15}. Passing changes are grouped for owner review; failed files are
left for manual migration. Compose also combines LLM edits, automatic validation, and
human review, but its repository\discretionary{-}{}{-}local agents find locations
themselves and can make multiple passes; users can record and select feedback from saved
reviews for a later authorized iteration (§4.4); and review spans targets through edit
groups and semantic clusters (§4). SapFix combines generated patches, testing, and
developer review to address observed crashes \cite{ref14}, whereas a Compose contract
specifies migration requirements for selected codebases.

Spotify's Honk runs a coding agent across repositories from a shared prompt, runs
applicable verifiers, and has an LLM compare the diff with the prompt before opening a
pull request \cite{ref23,ref24}. Spotify's Fleetshift tracks migration progress and
links to pull requests \cite{ref25}. Amazon Q Developer's Java transformation plans
project upgrades, edits code and dependencies, and iterates on build and test feedback
before developer acceptance \cite{ref26}. AWS Transform custom stores versioned
definitions for pilot and bulk runs, with validation commands and developer feedback
\cite{ref27,ref28}, while AWS Transform for .NET groups repository transformations and
supports requested refinements through checkpoints \cite{ref29}. GitHub Copilot
modernization reuses migration skills and keeps plans and tasks for agent execution
across repositories \cite{ref31}. Aviator Runbooks starts persistent repository sessions
from shared templates and uses feedback on generated pull requests to request edits
\cite{ref30}. Compose reuses written migration knowledge and organizes changes for
cross\discretionary{-}{}{-}target review (§4). Users can give feedback on changes,
including before opening pull requests, and use it to guide another iteration (§4.4).

ClangMR uses compiler\discretionary{-}{}{-}based matching and MapReduce to refactor C++
\cite{ref13}. OpenRewrite applies reusable recipes to
type\discretionary{-}{}{-}attributed, format\discretionary{-}{}{-}preserving source
trees; they can scan repositories, collect information, and change or generate files
\cite{ref16}. Polyglot Piranha composes rewrite rules for API migrations and
dead\discretionary{-}{}{-}code cleanup across languages \cite{ref17}. These engines
apply predefined transformations deterministically. Compose's
target\discretionary{-}{}{-}local agent instead chooses edits from written requirements
and local source context (§3.2), and can use deterministic tools such as OpenRewrite
under workspace policy.

PyCraft expands before/after examples, filters variants with static and dynamic checks,
and infers reusable rules \cite{ref33}. CodePlan plans
repository\discretionary{-}{}{-}level LLM edits using dependency and
change\discretionary{-}{}{-}impact analysis, revising its plan from
correctness\discretionary{-}{}{-}oracle feedback \cite{ref32}. Compose instead delegates
edit choices to each target's agent (§3.2) and schedules independent targets with write
checks rather than planning across dependencies (§3.1). This separation lets Compose
adopt more capable coding agents without changing its contract or review workflow.

LASE infers context\discretionary{-}{}{-}aware edit scripts from several before/after
examples and applies them to matching code \cite{ref34}; Refazer learns syntactic
program transformations from examples \cite{ref35}. Getafix clusters past bug fixes into
repair\discretionary{-}{}{-}pattern hierarchies to suggest fixes \cite{ref36}, while
Revisar clusters edits from repository histories into patterns for
code\discretionary{-}{}{-}analyzer quick fixes \cite{ref37}. Critics generalizes a
selected change into a template to find similar edits and inspect inconsistencies
\cite{ref38}; ClusterChanges uses def\discretionary{-}{}{-}use relationships to divide
tangled review changesets into independent partitions \cite{ref39}. Compose groups edits
by mechanical similarity, then clusters those groups semantically (§4.1--4.2). Its
groups summarize agent\discretionary{-}{}{-}made edits rather than define
transformations to apply, and support decisions at group or cluster scope.

MigrationBench checks whether migrated Java code builds, passes tests, produces class
files for the target version, preserves test\discretionary{-}{}{-}method identities, and
runs no fewer tests \cite{ref40}. FreshBrew checks compilation, unchanged original
tests, and bounded coverage loss \cite{ref41}. Both evaluate single repositories. Our
evaluation (§5) uses comparable per\discretionary{-}{}{-}target criteria and measures
how edit grouping and semantic clustering condense changes for review.

\section{Conclusion}
\label{sec:8}
Compose coordinates coding agents across one or more repositories using a shared
migration contract; the agents adapt edits to each repository. Persistent execution
records, validation evidence, and grouped review connect the migration intent to those
edits and later corrections. The user can track progress and review related changes
across selected repositories in a consolidated interface, with access to individual
occurrences and per\discretionary{-}{}{-}target outcomes. This supports directing the
migration as a whole without reconstructing its state from separate agent conversations
and repository diffs.

We studied ten historical open\discretionary{-}{}{-}source migrations and a parser SDK
migration across 350 repositories at Microsoft. In the SDK migration, 4,036 edit
occurrences formed 11 edit groups, seven of which covered 99.6\% of the occurrences. In
the open\discretionary{-}{}{-}source migrations, edit grouping condensed repetitive
edits, while semantic clustering related edits that repeated little. In both settings,
review feedback guided later iterations that completed the migrations left incomplete by
the first iteration. Domain expertise remains necessary to judge contextual exceptions;
Compose provides a common basis for applying that judgment across the migration.

\section*{Acknowledgments}
We thank Akash Lal and Peter Bodik for early discussions that helped shape the direction
of this work. Akash also provided internal benchmarks that informed how we scaled the
technique.

\bibliographystyle{ACM-Reference-Format}
\begingroup
\interlinepenalty=10000
\useOriginalUrlSetting
\Urlmuskip=0mu
\makeatletter
\@rightskip=0pt plus 2em
\makeatother

\endgroup
\end{document}